\documentclass[utf8]{frontiersinFPHY_FAMS-Arxiv}

\usepackage{lmodern}
\setcitestyle{square}
\usepackage{graphicx}
\usepackage{url,hyperref,lineno,microtype,subcaption}
\usepackage{setspace,booktabs,tabularx,tikz}
\usetikzlibrary{arrows.meta,calc}
\def\keyFont{\fontsize{8}{11}\helveticabold}
\def\firstAuthorLast{Vazquez}
\def\Authors{Federico Vazquez\,$^{1,*}$}
\def\Address{$^{1}$Instituto de Cálculo, FCEN, Universidad de Buenos Aires and CONICET, C1428EGA Buenos Aires, Argentina}
\def\corrAuthor{Federico Vazquez}
\def\corrEmail{fede.vazmin@gmail.com}
\begin{document}
\onecolumn
\firstpage{1}
\title[Higher-Order Social Dynamics]{Higher-Order Social Dynamics: From Group Interactions to Collective Phenomena}
\author[\firstAuthorLast]{\Authors}
\address{}
\correspondance{}
\extraAuth{}
\maketitle

\begin{abstract}
\section{}
Higher-order social dynamics investigates how group interactions shape collective phenomena such as opinion formation, consensus, and social contagion. Hypergraphs and simplicial complexes provide natural mathematical frameworks for incorporating these interactions into models of social dynamics. In this Mini Review, we identify four fundamental ingredients of higher-order social dynamics: group organization, group composition, social impact functions, and update mechanisms. Within this conceptual framework, we review recent analytical and numerical advances in opinion dynamics and social contagion. The models reviewed reveal a rich variety of collective phenomena, including nonmonotonic dependencies of consensus times on group size and nonlinear social influence, stabilization of opinion coexistence, fragmentation, bistability, critical mass phenomena, and changes in the nature of phase transitions. A central conclusion emerging from these studies is that collective behavior is determined by the interplay between microscopic interaction mechanisms and structural properties, such as group size, connectivity, and spectral dimension. Finally, we discuss open theoretical challenges concerning the connection between microscopic mechanisms and collective phenomena, structural heterogeneity, the coevolution of individual states and group organization, and the development of effective descriptions at different dynamical scales.
\tiny
\keyFont{\section{Keywords:} Higher-order interactions, social dynamics, hypergraphs, social impact functions, opinion dynamics, consensus formation, social contagion, collective phenomena}
\end{abstract}

\section{Introduction}

Understanding how collective social phenomena emerge from interactions among individuals is a central problem in social physics. Tools and concepts from statistical physics have provided valuable insights into opinion dynamics, consensus formation, collective decision-making, polarization, and the spreading of information and behaviors \citep{CastellanoSocial2009}. These approaches typically describe social systems as populations of interacting agents whose microscopic rules give rise to collective patterns at the macroscopic level.

Many social interactions naturally take place within groups. Individuals exchange information, discuss opinions, and adopt behaviors in settings such as meetings, classrooms, households, and online communities. Individual decisions, such as whether to change an opinion or adopt a behavior, may depend not only on the opinions or behaviors of other individuals but also on the organization of social interactions (how individuals are arranged into potentially overlapping groups) and the composition of these groups (how opinions or behaviors are distributed within each group). Social reinforcement, conformity, and peer pressure provide examples of group influence \citep{Greening2015,Iacopini2019,Horstmeyer2020,CentolaMacy2007,Centola2010}.

The growing interest in higher-order networks has stimulated the development of mathematical frameworks that explicitly incorporate group interactions into dynamical models. Hypergraphs and simplicial complexes have become increasingly popular representations of collective processes involving multiple agents \citep{Battiston2020,Battiston2021,Arruda2024}. Their application to social dynamics has revealed nontrivial dependencies of consensus times on group size, changes in the stability of collective states, and modifications in the nature of phase transitions.

Higher-order interactions also play an important role in the evolution of cooperation and collective decision-making. In the context of evolutionary game theory, the authors in \citep{AlvarezRodriguez2021} investigated public goods games on hypergraphs, showing how group size and structural heterogeneity shape the conditions for the emergence of cooperation. In particular, larger groups can promote cooperation in sparse hypergraphs by reducing the critical value of the reduced synergy factor required for its emergence. More broadly, the work in \citep{Battiston2025} highlighted the potential of higher-order social networks to advance our understanding of collective human behaviour, including cooperation, coordination, strategic decision-making, and moral behaviour. These studies further illustrate the importance of the interplay between group organization and individual decision-making mechanisms in shaping collective social phenomena.

In this Mini Review, we focus on the mechanisms through which group interactions influence opinion dynamics, consensus formation, and social contagion. We examine the interplay between nonlinear social influence, group size, interaction topology, and structural adaptation, and identify open theoretical challenges.

\section{Modeling Higher-Order Social Interactions}

\begin{figure}[htbp]\centering
\includegraphics[width=\textwidth]{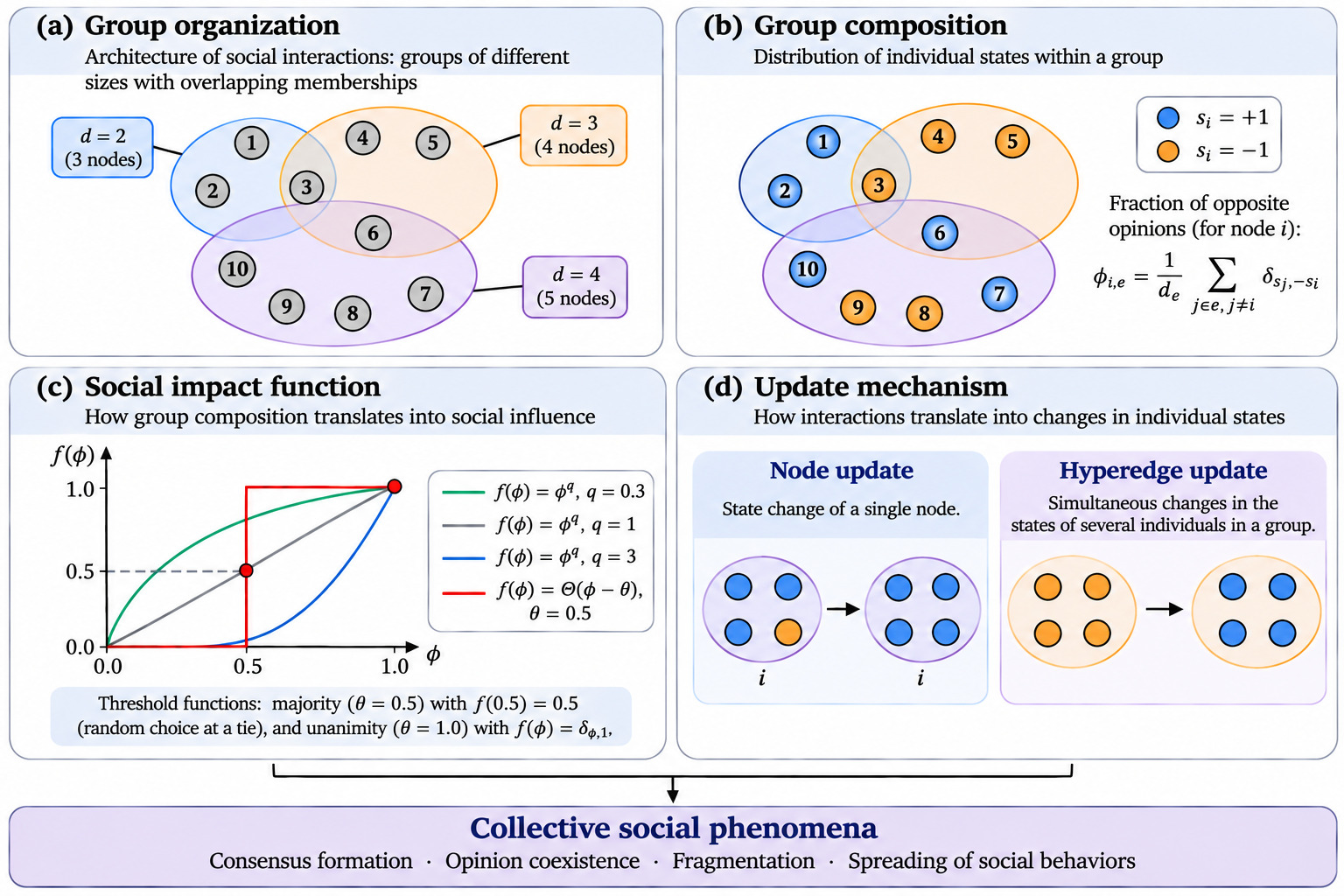}
\caption{Fundamental ingredients of higher-order social dynamics. (a) Group organization, illustrated by three overlapping groups of sizes 3, 4, and 5. (b) Group composition specifies individual states within each group. (c) Social impact functions describe how composition determines influence. (d) Node and hyperedge updates induce individual and simultaneous state changes, respectively. Their interplay gives rise to diverse collective social phenomena.}\label{fig:framework}
\end{figure}

We identify four fundamental ingredients of higher-order social dynamics (Fig.~\ref{fig:framework}): group organization, group composition, social impact function, and update mechanism.

\subsection{Group organization} 

A hypergraph $\mathcal{H}=(\mathcal{V},\mathcal{E})$ consists of a set of $N$ nodes
$\mathcal{V}=\{1,2,\ldots,N\}$, representing individuals, and a set of $M$ hyperedges
$\mathcal{E}=\{e_1,e_2,\ldots,e_M\}$, each connecting a subset of nodes and representing an interacting group. A hyperedge $e$ of order $d_e=|e|-1$ connects $d_e+1$ distinct nodes, with $d_e=1$ corresponding to a pairwise interaction. Simplicial complexes are a particular class of hypergraphs that impose an additional structural constraint: if a group of nodes forms a simplex, then all nonempty subsets of that group must also belong to the complex as lower-order simplices \citep{Battiston2020,Battiston2021}. For instance, the presence of a three-node simplex necessarily implies the existence of all three pairwise connections among its nodes. Group organization encodes group sizes, overlapping memberships, and structural correlations.

\subsection{Group composition} 

Each individual has a state $s_i$, representing an opinion, behavior, or level of awareness. Group composition is specified by $\mathbf s_e=(s_j)_{j\in e}$. In binary opinion models ($s_i=\pm1$), a natural measure relative to a focal individual $i$ is the fraction of other members holding the opposite opinion,
\begin{equation}\label{eq:phi}
\phi_{i,e}=\frac{1}{d_e}\sum_{j\in e,\,j\ne i}\delta_{s_j,-s_i}.
\end{equation}
For continuous states, relevant measures include the mean, dispersion, or differences between opinions.

\subsection{Social impact function} 

This function characterizes how group composition translates into social influence. Under a node-update mechanism in which a randomly selected agent interacts with a uniformly selected incident hyperedge, the flipping probability is \citep{Llabres2026}
\begin{equation}\label{eq:flip}
P_i(s_i\to-s_i)=\frac{1}{\kappa_i}\sum_{e\in\mathcal E_i}f(\phi_{i,e}),
\end{equation}
where $\mathcal E_i$ is the set of incident hyperedges and $\kappa_i=|\mathcal E_i|$ is the hyperdegree. The power-law function
\begin{equation}\label{eq:power} f(\phi)=\phi^q,\qquad q>0,\end{equation}
encompasses linear ($q=1$), sublinear ($q<1$), and superlinear ($q>1$) influence \citep{Kim2025,Llabres2026}. Threshold mechanisms can be described by
\begin{equation}\label{eq:threshold} f(\phi)=\Theta(\phi-\theta).\end{equation}
For majority-based influence ($\theta=0.5$), we set $\Theta(0)=0.5$, so that either opinion is chosen at random in a tie. For unanimity influence ($\theta=1$), we instead set $f(\phi)=\delta_{\phi,1}$. Classical antecedents of these mechanisms include nonlinear q-voter and majority-rule models \citep{CastellanoQ2009,Krapivsky2003}.

In social contagion, $\phi_{i,e}$ represents the fraction of active individuals among the other group members and the impact function determines a transition rate. In simplicial contagion \citep{Iacopini2019},
\begin{equation}\label{eq:unanimity} f_d(\phi)=\beta_d \, \delta_{\phi,1},\end{equation}
where $\beta_d$ is the transmission rate of a simplex of order $d$. The total activation rate is
\begin{equation}\label{eq:activation} W_i(0\to1)=\sum_{e\in\mathcal E_i}f_{d_e}(\phi_{i,e}).\end{equation}
In continuous-state models, influence may depend on agreement among group members. In the three-body consensus model introduced by \citet{Neuhauser2020}, the opinion $x_i$ of agent $i$ evolves according to  
\begin{equation}\label{eq:threebody}
\dot x_i=\sum_{e=\{i,j,k\}\in\mathcal E}g(|x_j-x_k|)(x_j+x_k-2x_i),
\end{equation}
where $g(z)=e^{-\lambda z}$ with $\lambda>0$ assigns greater influence to individuals holding similar opinions.

\subsection{Update mechanism} 

A group interaction may induce a change in the state of a single node (node update), as in hypergraph-voter models and simplicial contagion, or simultaneous changes in the states of several individuals (hyperedge update), as in bounded-confidence and rumor models \citep{Schawe2022,Oliveira2026}. Adaptive models additionally incorporate structural updates, allowing group organization and individual states to coevolve \citep{Horstmeyer2020}.

\section{Opinion Dynamics and Consensus Formation}

\subsection{Nonlinear group influence and opinion shifts} \citet{Neuhauser2020} investigated continuous-state consensus dynamics based on Eq.~\eqref{eq:threebody}. For complete three-body hypergraphs, nonlinear influence breaks conservation of the average opinion $\bar x=N^{-1}\sum_i x_i$. For binary initial opinions and $\lambda>0$, the average shifts towards the initial majority, whereas $\lambda<0$ produces a shift towards a more balanced opinion. For $\lambda=0$, the average is conserved. On modular hypergraphs, asymmetric intercommunity hyperedges can favor one opinion cluster over another. Strong nonlinear influence can generate fast local consensus followed by slower global consensus. Majority-rule dynamics on modular and heterogeneous hypergraphs provides a complementary perspective on collective ordering \citep{Noonan2021}.

\subsection{Competition between group size and nonlinearity} \citet{Kim2025} investigated the group-driven voter model with Eq.~\eqref{eq:power} for integer $q$ (sampling with replacement). For annealed uniform hypergraphs of order $d\geq2$ and $q\geq2$, the mean consensus time from a balanced initial condition scales as
\begin{equation}\label{eq:logtime} \tau(N;d,q)\sim A(d,q)\ln N.\end{equation}
For $q=2$,
\begin{equation}\label{eq:q2time} \tau(N;d,2)\sim\frac{2d}{d-1}\ln N.\end{equation}
For three-node hyperedges ($d=2$), the consensus time decreases monotonically with $q$, whereas for population-wide groups ($d=N-1$) it increases with integer $q\geq2$. For intermediate group sizes, an optimal nonlinearity $q^*$ may minimize the consensus time.

\subsection{Stability of collective states and temporal rescaling} \citet{Llabres2026} extended the hypergraph-voter model to arbitrary real $q>0$. For complete $d$-hypergraphs with $d>1$, the thermodynamic-limit evolution of the density $x$ of opinion $+1$ is
\begin{equation}\label{eq:drift} \dot x=x(1-x)(2x-1)H_d(x;q).\end{equation}
Sublinear influence ($q<1$) stabilizes symmetric coexistence ($x=1/2$), whereas superlinear influence ($q>1$) drives the system towards absorbing consensus ($x=0$ or $1$). The linear case ($q=1$) separates these regimes, where $x$ is conserved ($dx/dt=0$) in the deterministic limit. For $q=2,3$,
\begin{equation}\label{eq:rescale} H_d(x;q)=1-\frac{1}{d^{q-1}}.\end{equation}
The hyperedge order $d$ thus rescales the characteristic macroscopic timescale by $(1-d^{1-q})^{-1}$ relative to the large-group limit, without altering fixed points or their stability. Furthermore, a broad class of node-update social impact models admits an exact microscopic mapping onto pairwise dynamics on weighted projected networks, with weights generally depending on instantaneous node states.

\subsection{Adaptive interactions and fragmentation} 

\citet{Horstmeyer2020} introduced majority-based peer pressure on three-node simplices into the adaptive voter model. Their numerical results indicate a shift of the fragmentation transition towards lower rewiring probabilities as peer pressure increases. Peer pressure enhances drift towards the majority opinion and accelerates the depletion of active interactions. Active 2-simplices disappear before active edges. Group splitting and merging provide alternative adaptation mechanisms in hypergraph voter models \citep{Papanikolaou2022}.

\subsection{Bounded-confidence dynamics} 

\citet{Schawe2022} extended the Deffuant model to hypergraphs. All members adopt their average opinion when
\begin{equation}\label{eq:confidence} \max_{i\in e}x_i-\min_{i\in e}x_i<\epsilon,\end{equation}
where $\epsilon$ is the confidence threshold. A single dissenting individual may block an entire group. For independent initial opinions uniformly distributed in $[0,1]$, integrating over the minimum opinion gives the interaction probability $P_{\rm int}(d,\epsilon)=\epsilon^d[1+d(1-\epsilon)]$, which decays exponentially with $d$ at fixed $0<\epsilon<1$.

Using the average relative size $S$ of the largest opinion cluster as an order parameter, the authors found that for Erd\H{o}s--R\'enyi hypergraphs with mean hyperdegree $\langle\kappa\rangle=10$, the transition sharpens with system size $N$ for $d=1,2$, whereas a smooth crossover emerges for $d=4,5$, with $d=3$ intermediate. The peak of the variance of $S$, $\mathrm{Var}(S)$, sharpens for $d\leq2$, while $\mathrm{Var}(S)$ decreases for $d=4,5$. The sharp transition reappears for $d=5$ at $\langle\kappa\rangle=150$. Besides, spatially embedded regular hypergraphs retain a phase transition. These results highlight the interplay between group size, connectivity, and compromise mechanisms in determining order-disorder transitions. Other hypergraph bounded-confidence models exhibit opinion jumping and nontrivial convergence times \citep{Hickok2022}.

\section{Social Contagion and Information Spreading}

Social contagion involves reinforcement mechanisms in which exposure to multiple individuals promotes adoption \citep{CentolaMacy2007,Centola2010}. Group interactions may influence activation, persistence, and extinction of spreading activity \citep{Arruda2024}.

\subsection{Social reinforcement and critical mass} 

\citet{Iacopini2019} introduced a simplicial contagion model based on Eq.~\eqref{eq:unanimity}, and where active individuals spontaneously become susceptible at rate $\mu$. Within the mean-field approximation, the average social
impact function $f_d(\phi)$ of a simplex of order $d$ is given by $\beta_d \, \rho^d$, where $\rho$ denotes the global density of active nodes, whose time evolution is governed by
\begin{equation}\label{eq:simplicial} \dot\rho=-\mu\rho+(1-\rho)\sum_{d=1}^{D}\beta_d\langle\kappa_d\rangle\rho^d,\end{equation}
where $D$ is the maximum simplex order and $\langle\kappa_d\rangle$ is the mean hyperdegree of order $d$. For $D=2$, defining $\lambda_d=\beta_d\langle\kappa_d\rangle/\mu$ and measuring time in units of $\mu^{-1}$ yields
\begin{equation}\label{eq:contagion} \dot\rho=-\rho+\lambda_1\rho(1-\rho)+\lambda_2\rho^2(1-\rho).\end{equation}
Besides the absorbing state $\rho^*=0$, the stationary solutions are
\begin{equation}\label{eq:roots} \rho_\pm^*=\frac{\lambda_2-\lambda_1\pm\sqrt{(\lambda_1+\lambda_2)^2-4\lambda_2}}{2\lambda_2}.\end{equation}
For $\lambda_2\leq1$, the absorbing-active transition is continuous at $\lambda_1=1$. For $\lambda_2>1$, it becomes discontinuous, with bistability in the physical parameter region satisfying
\begin{equation}\label{eq:bistability} 2\sqrt{\lambda_2}-\lambda_2<\lambda_1<1.\end{equation}
The stable absorbing and active states are separated by the unstable solution $\rho_-^*$, which determines the critical mass of initial active individuals required for widespread adoption.

\subsection{Group-dependent spreading and extinction} 

\citet{Oliveira2026} developed a hypergraph rumor model with ignorant, spreader, and stifler states. It combines threshold-based hyperedge transmission (ignorants become spreaders) with node-update annihilation (a spreader becomes a stifler and ceases propagating the rumor). Annihilation is activated when the fraction of incident hyperedges aware of the rumor reaches a threshold $\theta_\alpha$.
For sufficiently low thresholds, annihilation requires no additional spreading events, producing exponential relaxation. At larger thresholds, further spreading events may be needed, leading to absorption times scaling as
\begin{equation}\label{eq:rumortime} \tau\sim\lambda^{-1},\end{equation}
where $\lambda$ is the spreading rate. Boundaries associated with the minimum and maximum hyperdegrees are
\begin{equation}\label{eq:rumorthreshold} \theta_{\alpha,1}=1/\kappa_{\max},\qquad \theta_{\alpha,2}=1/\kappa_{\min}.\end{equation}
Structural heterogeneity may therefore produce mixed subcritical behavior. The authors observed continuous transitions in the investigated regimes. For a homogeneous ensemble, the final stifler density scales as $z(\lambda_c)\sim N^{-0.56}$ at criticality, compared with $z\sim N^{-1}$ below criticality. Comparisons with Telegram and email cascades connect the model to observed information spreading.

\subsection{Critical behavior and structural fluctuations} 

\citet{Meloni2026} investigated higher-order contagion using a mesoscopic Langevin description of the form
\begin{equation}\label{eq:langevin} \partial_t\rho=a\rho+b\rho^2-c\rho^3+\mathcal D\nabla^2\rho+\sigma\sqrt{\rho}\,\eta,\end{equation}
where $\eta$ is Gaussian white noise. For Eq.~\eqref{eq:contagion}, the deterministic coefficients are $a=\lambda_1-1$, $b=\lambda_2-\lambda_1$, and $c=\lambda_2$. At mean-field level, for $c>0$, the transition is continuous for $b<0$ and discontinuous for $b>0$, with a tricritical point at $a=b=0$.

The stability of discontinuous transitions against disorder depends strongly on the network spectral dimension. The spectral dimension $d_s$ characterizes the large-scale diffusive properties of a network through the asymptotic decay of the return probability of a random walker, $P_{\mathrm{ret}}(t)\sim t^{-d_s/2}$. Lower spectral dimensions are associated with slower relaxation of local perturbations, enhancing the relevance of fluctuations and structural heterogeneity, which can destabilize collective states and alter the nature of phase transitions predicted by mean-field theory. Simulations on hierarchical modular networks showed that even weak quenched disorder in local transmission rates can suppress the discontinuity. Simulations on networks with tunable spectral dimensions support a scenario in which mean-field discontinuous transitions are rounded into continuous ones by disorder for $d_s<4$, whereas mean-field-like discontinuous transitions are recovered for $d_s>4$. These results highlight the role of dimensionality in the robustness of discontinuous transitions induced by nonlinear reinforcement.

\section{Discussion and Open Challenges}

Recent advances in higher-order social dynamics have revealed a rich variety of collective phenomena arising from interactions among groups of individuals. The studies reviewed here (Table~\ref{tab:models}) demonstrate that group interactions can modify the stability of collective states, generate nontrivial dependencies of ordering timescales on group size, and qualitatively alter the nature of phase transitions. These phenomena emerge from the interplay between the four fundamental ingredients identified in Section 2: group organization, group composition, social impact functions, and update mechanisms. Understanding how these ingredients jointly determine collective behavior raises several theoretical challenges.

\textbf{From microscopic mechanisms to collective phenomena.} A major theoretical challenge is to identify general principles connecting group-level interaction mechanisms with macroscopic behavior. Although nonlinear social influence appears recurrently across different models, its collective consequences can differ substantially. For instance, the interplay between group size and the degree of nonlinearity of the social impact function can lead to nonmonotonic dependencies of consensus times on these parameters \citep{Kim2025}. Moreover, nonlinear social influence can determine the stability of consensus and coexistence states \citep{Llabres2026}, while collective bounded-confidence mechanisms can suppress sharp order-disorder transitions \citep{Schawe2022}. In social contagion, nonlinear reinforcement can generate discontinuous transitions and critical mass phenomena \citep{Iacopini2019}. These results motivate the development of a systematic classification of social impact functions and update mechanisms according to the collective phenomena they generate.

\textbf{Structural heterogeneity and group organization.} Much of our analytical understanding relies on relatively simple interaction structures, such as complete or homogeneous hypergraphs. Real social systems, however, exhibit heterogeneous group sizes, overlapping memberships, community organization, and correlations between interactions of different orders. Moreover, as illustrated by \citet{Meloni2026}, global structural properties such as the spectral dimension can determine the stability of discontinuous transitions against disorder. Developing analytical approaches that incorporate both local structural correlations and global topological properties constitutes an important direction for future research.

\textbf{Coevolution of individual states and group organization.} Social groups are not static entities. Individuals may join or leave groups depending on their opinions, interests, or previous experiences, while the composition of these groups influences subsequent individual decisions. Although adaptive higher-order models have begun to explore this feedback \citep{Horstmeyer2020}, the consequences of dynamically evolving group structures remain relatively unexplored. Extending coevolutionary models to incorporate group formation, dissolution, and changes in group size and membership could provide new insights into the emergence and persistence of social fragmentation and polarization.

\textbf{Effective descriptions and dynamical scales.} Another relevant theoretical question concerns the conditions under which higher-order social dynamics can be captured by simpler effective descriptions. Recent studies have established exact microscopic mappings for certain classes of social impact models \citep{Llabres2026} and effective equivalences at mesoscopic scales \citep{Meloni2026}. Understanding which structural and dynamical properties must be retained to reproduce particular observables, transient dynamics, or critical behavior remains an open problem \citep{Arenas2026,Lucas2026}.

Ultimately, a central goal of higher-order social physics is to establish quantitative connections between the organization of social interactions, the mechanisms governing individual decision-making, and emerging collective phenomena. Achieving this goal will require further analytical developments in statistical physics and network science, complemented by empirical validation of the proposed models.


\section*{Author Contributions}
FV conceived, researched, and wrote the manuscript, and approved the submitted version.

\section*{Funding}
The author declares that no financial support was received
for the research, authorship, and/or publication of this article.

\section*{Conflict of Interest}
The author declares that the research was conducted in the absence of any commercial or financial relationships that could be construed as a potential conflict of interest.

\section*{Acknowledgments}
The author thanks Jaume Llabrés, Raúl Toral, and Maxi San Miguel for fruitful discussions on voter models on hypergraphs. The author also acknowledges the Instituto de Cálculo (Universidad de Buenos Aires) and CONICET for institutional support.

The author used ChatGPT (OpenAI, GPT-6.2, https://chatgpt.com/) to assist with literature exploration, manuscript organization, drafting and language editing, and the design of the conceptual figure. The author takes full responsibility for the scientific content, accuracy, and interpretation of the results presented in this manuscript.

\clearpage

\begin{table}[htbp]\centering\small
\caption{Microscopic mechanisms and emerging collective phenomena in higher-order social dynamics. Results apply to the structures and parameter regimes investigated in each study.}\label{tab:models}
\begin{tabularx}{\textwidth}{@{}p{.18\textwidth}p{.19\textwidth}p{.23\textwidth}X@{}}\toprule
Reference & Dynamical model & Microscopic mechanism & Main results\\\midrule
\citet{Neuhauser2020}&Continuous-opinion consensus&Nonlinear three-body influence&Non-conservation of mean opinion; asymmetric cluster influence.\\\addlinespace
\citet{Kim2025}&Group-driven voter&Power-law impact&$\tau\sim A(d,q)\ln N$; optimal ordering conditions.\\\addlinespace
\citet{Llabres2026}&Hypergraph voter&$f(\phi)=\phi^q$, $q>0$&Stable coexistence for $q<1$ and stable consensus for $q>1$; temporal rescaling by $(1-d^{1-q})^{-1}$ for $q=2,3$, $d>1$.\\\addlinespace
\citet{Horstmeyer2020}&Adaptive simplicial voter&Majority peer pressure and adaptation&Shift of fragmentation transition; faster ordering and fragmentation dynamics.\\\addlinespace
\citet{Schawe2022}&Higher-order Deffuant&Collective bounded confidence&Suppression and recovery of sharp order-disorder transitions.\\\addlinespace
\citet{Iacopini2019}&Simplicial contagion&Unanimity-based reinforcement&Discontinuous transitions for $\lambda_2>1$; bistability and critical mass.\\\addlinespace
\citet{Oliveira2026}&Hypergraph rumor&Threshold spreading and group-dependent annihilation&Distinct subcritical regimes; $\tau\sim\lambda^{-1}$ in slow-annihilation regime.\\\addlinespace
\citet{Meloni2026}&Higher-order contagion&Nonlinear activation, fluctuations, disorder&Evidence for rounding for $d_s<4$ and recovery of mean-field-like behavior for $d_s>4$.\\\bottomrule
\end{tabularx}\end{table}
\end{document}